\documentclass[10pt]{article}
\usepackage{qite}

\usepackage{amsmath,amssymb,amsthm}
\usepackage{graphicx}
\theoremstyle{definition}
\newtheorem{thm}{Theorem}
\newtheorem{defn}{Definition}
\newtheorem{lem}{Lemma}
\usepackage{braket}
\usepackage[numbers,sort&compress]{natbib}

\newcommand{\nn}{\nonumber \\}

\newenvironment{textmath}{\(\displaystyle}{\)}

\def\Def{:=}
\def\DEF{\stackrel{\textrm{def}}\Longleftrightarrow}

\def\AND{\;\text{and}\;}

\def\E{\mathcal{E}}
\def\F{\mathcal{F}}

\def\X{\mathcal{X}}
\def\T{\mathcal{T}}

\def\H{\mathcal{H}}
\def\P{\mathcal{P}}
\def\S{\mathcal{S}}
\def\O{\mathcal{O}}
\def\G{\mathcal{G}}

\def\C{\mathcal{C}}
\def\D{\mathcal{D}}
\def\Pe{P_e}

\def\iid{i.i.d.~}
\def\wrt{w.r.t.~}

\def\oneover#1{\frac{1}{#1}}

\def\bigzerou{{\lower2ex\hbox{\Large 0}}}
\def\bigzerol{{\lower-.1ex\hbox{\Large 0}}}

\def\Tr{\mathrm{Tr}\,} 
\def\norm#1{|\!| #1 |\!|}
\def\tnorm#1{|\!| #1 |\!|_1}

\def\pure#1{\ket{#1}\!\bra{#1}}

\def\Do{\overline{D}}
\def\Du{\underline{D}}
\def\Io{\overline{I}}
\def\Iu{\underline{I}}

\begin{document}

\title{
On general formulas for c-q channel resolvability,\\
private capacity, and q-q capacity
}

\author{
Tomohiro Ogawa \\
ogawa@is.uec.ac.jp
}

\seteaddress{
Graduate School of Information Systems,\\
University of Electro-Communications,\\
1-5-1 Chofugaoka Chofu-shi, Tokyo, 182-8585, Japan.
}

\abstract{
In classical channels, Han-Verd\'u \cite{HV:1993,Han:Springer2003}
proposed the idea of channel
resolvability coding, which is a method to approximate output statistics
of a given channel by choosing an appropriate ensemble of the channel
input.  Later Devetak \cite{Devetak:IT2005} applied
channel resolvability coding
implicitly to the study of the private capacity for c-q channels
and developed the argument to relate the private capacity to
the q-q capacity.
Hayashi \cite{Hayashi:IT2006,Hayashi:Springer2006}
studied the theory of channel
resolvability further and showed the relation to wiretap channel coding
explicitly both in the classical case \cite{Hayashi:IT2006}
and the quantum case \cite{Hayashi:Springer2006}.
In this study, we show an improved non-asymptotic inequality for c-q channel
resolvability.  As a result, we show general formulas for
the c-q channel resolvability, the private capacity, and the q-q capacity.
}

\keywords{
channel resolvability,
private capacity,
quantum capacity,
information spectrum
}

\maketitle




\section{c-q Channel Resolvability}

In this section we review the theory of
c-q channel resolvability \cite{Hayashi:Springer2006}.
Let $\H$ be a Hilbert space and consider a c-q channel
represented by a map,
\begin{align}
V:x\in\X\rightarrow V_x\in\S(\H),
\label{eq:1}
\end{align}
where $\X$ is a finite set and
$\S(\H)$ denotes the set of density operators
on a Hilbert space $\H$.
We consider independent and identical usage of the channel $V$
and define the following map:
\begin{multline}
V^n : x^n=(x_1,x_2,\dots,x_n)\in\X^n \\
\mapsto V_{x^n}:=V_{x_1}\otimes V_{x_2}\otimes\dots\otimes V_{x_n}
\in\S(\H^{\otimes n}),
\label{eq:2}
\end{multline}
which is called the \iid extension of $V$.
Let $P(x)$ be a probability function on $\X$.
If $x^n=(x_1,x_2,\dots,x_n)$ arises subject to the \iid extension
of $P(x)$,
\begin{align}
P^n(x^n):=P(x_1)P(x_2)\dots P(x_n),
\label{eq:3}
\end{align}
the output statistics of the channel is described by the density operator,
\begin{align}
V_{P^n}:=\sum_{x^n\in\X^n}P^n(x^n)V_{x^n}.
\label{eq:4}
\end{align}

The aim of channel resolvability coding is
to simulate the output statistics of $V^n$ in the following manner.
We choose a subset $\Phi_n=\{x_1^n,x_2^n,\dots,x_{L_n}^n\}\subset\X^n$,
which is called a code, and send an element of $\Phi_n$ randomly
subject to the uniform distribution on $\Phi_n$.
Then the output of the channel is described
by the density operator,
\begin{align}
V_{\Phi_n}:=
\oneover{L_n}\sum_{l=1}^{L_n}V_{x_l^n}.
\label{eq:5}
\end{align}
We measure the performance of the code in two view points.
One is the approximation measure described by the trace distance:
\begin{align}
d(V_{\Phi_n},V_{P^n}):=
\left\Vert
\oneover{L_n}\sum_{l=1}^{L_n}V_{x_l^n}-V_{P^n}
\right\Vert_1.
\label{eq:6}
\end{align}
The other is the size $L_n=|\Phi_n|$ of the code,
or required uniform randomness, in the asymptotic sense.
The resolvability capacity $C_R(P,V)$ with respect to (w.r.t.)
the input probability $P(x)$ is defined by
the infimum of the rate $\oneover{n}\log |\Phi_n|$
such that the approximation measure \eqref{eq:6} goes to zero asymptotically.
\begin{defn}[achievable rate]
\begin{multline}
\text{$R$ is achievable \wrt $P$}
\DEF
\exists\{\Phi_n\}_{n=1}^{\infty},
\\
\limsup_{n\to\infty}\frac{\log |\Phi_n|}{n}\le R
\;\AND
\lim_{n\to\infty}d(V_{\Phi_n},V_{P^n})=0.
\label{eq:7}
\end{multline}
\end{defn}
\begin{defn}[channel resolvability]
\begin{align}
C_R(P,V):=
\inf\Set{R |\text{$R$ is achievable \wrt $P$}}.
\label{eq:8}
\end{align}
\end{defn}

The coding theorem for c-q channel resolvability
shows that the channel resolvability
is closely related to the Holevo information (Holevo quantity),
\begin{align}
I(P,V):=\sum_{x\in\X}P(x)D(V_x||V_P),
\label{eq:9}
\end{align}
where $D(\cdot||\cdot)$ is the quantum relative entropy
defined for two density operators $\rho$ and $\sigma$ as
\begin{align}
D(\rho||\sigma):=\Tr \rho(\log\rho-\log\sigma).
\label{eq:10}
\end{align}
The following theorem was shown implicitly by
\cite{Devetak:IT2005} and explicitly by \cite{Hayashi:Springer2006}.
\begin{thm}[Hayashi \cite{Hayashi:Springer2006}, Devetak \cite{Devetak:IT2005}]
\begin{align}
C_R(P,V) \le I(P,V),
\label{eq:11}
\end{align}
\end{thm}
In other words, for any $R>I(P;V)$ there exists a code
with size $L_n=e^{nR}$ such that
$d(V_{\Phi_n},V_{P^n}) \xrightarrow{n\rightarrow\infty} 0$.


\section{Information Spectrum Method}

In this section we review the information spectrum method
\cite{HV:1993,Han:Springer2003,Nagaoka1998,NH:2007,HN:2002}
and state the main theorem.
Beyond \iid setting such as \eqref{eq:2} \eqref{eq:3},
we consider a general sequence of c-q channels
$\vec V =\{V^n\}_{n=1}^{\infty}$,
where $V^n$ is an arbitrary c-q channel for each $n$,
\begin{align}
V^n:x^n\in\X^n\mapsto V_{x^n}\in\S(\H^n).
\label{eq:12}
\end{align}
Here $\X^n$ should not always be the product set but
can be an arbitrary countable set for each $n$,
and also, $\H^n$ can be an arbitrary Hilbert space.
This general setting includes the \iid case
as one of the most simple example.

We can consider resolvability coding
over the general sequence of c-q channels
in the same way as the previous section.
In this case we consider a general sequence of probability functions
$\vec P=\{P^n\}_{n=1}^{\infty}$,
where each $P^n$ is a probability function on $\X^n$.
The achievable rate and the channel resolvability
\wrt $\vec P$ are defined as follows.
\begin{defn}[achievable rate]
\begin{multline*}
\text{$R$ is achievable \wrt $\vec P=\{P^n\}_{n=1}^{\infty}$}
\DEF
\exists\{\Phi_n\}_{n=1}^{\infty},
\\
\limsup_{n\to\infty}\frac{\log |\Phi_n|}{n}\le R
\;\AND
\lim_{n\to\infty}d(V_{\Phi_n},V_{P^n})=0.
\end{multline*}
\end{defn}
\begin{defn}[channel resolvability]
\begin{align*}
C_R(\vec P,\vec V):=
\inf\Set{a |\text{$R$ is achievable \wrt $\vec P$}}
\end{align*}
\end{defn}

Next we define an information quantity relevant to the Holevo information.
Given a Hermitian operator $A$, let $A=\sum_{i} a_i E_i$
be the spectral decomposition of $A$.
Then the positive part of $A$ is defined by
$A_+:=\sum_{i:\,a_i>0} a_i E_i$,
and we write the support projection of $A_+$ as
$\{A>0\}:=\sum_{i:\,a_i>0} E_i$
following the notation introduced in \cite{Nagaoka1998}.
Let
\begin{align*}
\delta_n(a|\vec P,\vec V):=
\sum_{x^n}P^n(x^n)\Tr V^n_{x^n}\Set{V^n_{x^n}-e^{na}V^n_{P^n}>0}.
\end{align*}
Then we can define inf- and sup-mutual information rate by
\begin{align}
\Iu(\vec P,\vec V)
:=\sup\Set{a|\lim_{n\to\infty} \delta_n(a|\vec P,\vec V)=1},
\label{eq:13}
\\
\Io(\vec P,\vec V)
:=\inf\Set{a|\lim_{n\to\infty} \delta_n(a|\vec P,\vec V)=0}.
\label{eq:14}
\end{align}
It is known that we have for the \iid case \eqref{eq:2} \eqref{eq:3} that
$\Iu(\vec P,\vec V)=\Io(\vec P,\vec V)=I(P,V)$
due to the theory of quantum hypothesis testing
\cite{NH:2007,HP:1991,ON:2000}.
The main purpose of this manuscript is to show the following theorem
and its implications related to the c-q private capacity
and the q-q channel capacity.
\begin{thm}\label{thm:resolvability}
\begin{align}
C_R(\vec P,\vec V)\le\Io(\vec P,\vec V)
\label{eq:15}
\end{align}
\end{thm}


\section{Non-Asymptotic Inequality}

In this section we show
a non-asymptotic inequality for c-q channel resolvability,
which is useful for the study of later sections,
and give a proof of Theorem~\ref{thm:resolvability}.
The following lemma \cite{DR:IT2009,Datta:IT2009} is essential
for the non-asymptotic inequality.
We show a different form from the original lemma
to be self-contained and give a slightly different proof.
\begin{lem}[Datta-Renner \cite{DR:IT2009,Datta:IT2009}]
\label{lem:Datta}
Given nonnegative operators $A$ and $B$,
let $(A-B)_+$ be the positive part of $A-B$
and $T_{A,B}:=B^{\oneover{2}}\{B+(A-B)_+\}^{-\oneover{2}}$.
Define a map by
\begin{align}
\F_{A,B}: X\mapsto \F_{A,B}(X)=T_{A,B}XT_{A,B}^*.
\label{eq:16}
\end{align}
Then we have
\begin{align}
\F_{A,B}(A)&\le B,
\label{eq:17}
\\
\Tr\F_{A,B}(A)&\le\Tr A,
\label{eq:18}
\\
\norm{A-\F_{A,B}(A)}_1&\le 2\sqrt{2}\sqrt{\Tr A \cdot \Tr(A-B)_+}.
\label{eq:19}
\end{align}
\end{lem}
\begin{proof}
For simplicity, we write
$B':=B+(A-B)_+$, $T:=T_{A,B}=B^{\oneover{2}}B'^{-\oneover{2}}$,
and $A':=\F_{A,B}(A)=TAT^*$.
First we have
\begin{align}
A=B+(A-B)\le B+(A-B)_+ = B',
\label{eq:20}
\end{align}
and hence, $A'=TAT^*\le TB'T^*=B$, which shows \eqref{eq:17}.
From $0\le B\le B'$ we have
\begin{align}
T^*T=B'^{-\oneover{2}}BB'^{-\oneover{2}} \le I,
\label{eq:21}
\end{align}
which yields $\norm{T}^2=\norm{T^*T}\le 1$
from the $C^*$ identity of the operator norm.
On the other hand \eqref{eq:21} leads to
\begin{align*}
\Tr A' = \Tr T^*T A \le \Tr A,
\end{align*}
which shows \eqref{eq:18}.
Next we prove \eqref{eq:19}. Using \eqref{eq:21} we have
\begin{align}
0 &\le (I-T^*)(I-T)
\nn
&=I+T^*T-(T+T^*)
\nn
&\le 2I-(T+T^*).
\label{eq:22}
\end{align}
From the triangle inequality, we have \cite{ON:2007}
\begin{align}
\tnorm{A-A'}
&=\tnorm{A-TAT^*}
\nn
&=\tnorm{TA(I-T^*)+(I-T)A}
\nn
&\le\tnorm{TA(I-T^*)}+\tnorm{(I-T)A}
\nn
&\le\norm{T}\tnorm{A(I-T^*)}+\tnorm{(I-T)A}
\nn
&\le 2\tnorm{A(I-T^*)},
\label{eq:23}
\end{align}
where we used
$\norm{T}\le 1$ and $\tnorm{(I-T)A}=\tnorm{A(I-T^*)}$.
From the Schwartz inequality, we have
\begin{align}
\tnorm{A(I-T^*)}
&=\tnorm{\sqrt{A}\sqrt{A}(I-T^*)}
\nn
&\le\sqrt{\Tr A \cdot \Tr A (I-T^*)(I-T)}.
\label{eq:24}
\end{align}
From \eqref{eq:22} and \eqref{eq:20}, we have
\begin{align}
&\Tr A(I-T^*)(I-T)
\le \Tr A \{2I -(T+T^*) \}
\nn
&\le \Tr B'\{2I-(T+T^*)\}
= 2 \{\Tr B' - \Tr \sqrt{B}\sqrt{B'} \}
\nn
&\le 2 \{\Tr B' - \Tr B \}
= 2 \Tr (A-B)_+,
\label{eq:25}
\end{align}
where we used $\sqrt{B}\le\sqrt{B'}$ in the last inequality.
Combining \eqref{eq:23} \eqref{eq:24} \eqref{eq:25},
we obtain \eqref{eq:18}.
\end{proof}

The following theorem is essential
to obtain a general formula for c-q channel resolvability
as the discussions below,
which was expected by the study of Hayashi \cite{Hayashi:Springer2006}.
In this study we show a more general form
that the operator $B$ can be arbitrary.

\begin{thm}\label{thm:non-asymp}
Given a c-q channel
$V:x\in\X\to V_x\in\S(\H)$
and a probability function $Q$ on $\X$,
let $X$ be a random variable subject to $Q$ and define
$V_Q:=E_Q[V_X]=\sum_{x\in\X}Q(x)V_x$.
Let $X_1,X_2,\dots,X_L$
be i.i.d. random variables subject to $Q$
for an integer $L$.
Then for any nonnegative operator $B$, we have
\begin{multline}
E\left\Vert \oneover{L}\sum_{l=1}^{L}V_{X_l}-V_{Q} \right\Vert_1
\\
\le 4\sqrt{2}\sqrt{E_Q\Tr(V_X-B)_+}
+\left(\frac{\Tr B}{L}\right)^{\oneover{2}}.
\label{eq:26}
\end{multline}
\end{thm}
\begin{proof}
Using the map \eqref{eq:16},
let $V_x':=\F_{V_x,B}(V_x)$ and $V_x'':=V_x-\F_{V_x,B}(V_x)$
for each $x\in\X$.
Then from Lemma \ref{lem:Datta} we have
\begin{align}
V_x'&\le B,
\label{eq:27}
\\
\norm{V_x''}_1&\le 2\sqrt{2}\sqrt{\Tr(V_x-B)_+},
\label{eq:28}
\end{align}
and $V_x=V_x'+V_x''$.
Note that
\begin{multline*}
\oneover{L}\sum_{l=1}^{L}V_{X_l}-V_{Q}
=\oneover{L}\sum_{l=1}^{L} \left( V'_{X_l} + V''_{X_l} \right)
- E_{Q}\left[ V'_X + V''_X \right]
\\
=\oneover{L}\sum_{l=1}^{L}V'_{X_l}-V'_{Q}
+\oneover{L}\sum_{l=1}^{L}V''_{X_l}-\sum_{x\in\X}Q(x)V''_x,
\end{multline*}
where $V'_Q:=E_Q[V'_X]$.
Hence from the triangle inequality, we have
\begin{multline}
E\left\Vert \oneover{L}\sum_{l=1}^{L}V_{X_l}-V_{Q} \right\Vert_1
\le E\left\Vert \oneover{L}\sum_{l=1}^{L}V'_{X_l}-V'_{Q} \right\Vert_1
\\ + 2 E_{Q}\norm{V''_X}_1.
\label{eq:29}
\end{multline}
We evaluate each term of the right hand side.
From \eqref{eq:28} we have
\begin{align}
2 E_Q\norm{V''_X}_1
&\le 4\sqrt{2} E_Q \sqrt{\Tr(V_X-B)_+}
\nn
&\le 4\sqrt{2} \sqrt{E_Q \Tr(V_X-B)_+},
\label{eq:30}
\end{align}
where we used Jensen's inequality due to
the concavity of the map $x\mapsto \sqrt{x}$.
On the other hand, from the Schwartz inequality
and the concavity again, we have
\begin{align}
&E\left\Vert \oneover{L}\sum_{l=1}^{L}V'_{X_l}-V'_{Q} \right\Vert_1
\nn
&=E\,\Tr B^{\oneover{2}}B^{-\oneover{2}}
\left\vert \oneover{L}\sum_{l=1}^{L}V'_{X_l}-V'_{Q} \right\vert
\nn
&\le E\left\{
\Tr B \cdot \Tr B^{-1}\left(
\oneover{L}\sum_{l=1}^{L} V'_{X_l}-V'_{Q} \right)^2
\right\}^{\oneover{2}}.
\nn
&\le \left\{
\Tr B \cdot E\,\Tr B^{-1}\left(
\oneover{L}\sum_{l=1}^{L} V'_{X_l}-V'_{Q} \right)^2
\right\}^{\oneover{2}}.
\label{eq:31}
\end{align}
Since $X_1,X_2,\dots,X_L$ are \iid random variables,
the expectation is evaluated as follows:
\begin{align}
&E\,\Tr B^{-1}\left(
\oneover{L}\sum_{l=1}^{L} V'_{X_l}-V'_{Q} \right)^2
\nn
&=\oneover{L^2}E\,\Tr B^{-1}\sum_{k,l=1}^{L}
\left( V'_{X_k}-V'_{Q} \right)\left( V'_{X_l}-V'_{Q} \right)
\nn
&=\oneover{L^2}E\,\Tr B^{-1}\sum_{l=1}^{L}
\left( V'_{X_l}-V'_{Q} \right)^2
\nn
&=\oneover{L}E_Q\,\Tr B^{-1}\left( V'_X-V'_Q \right)^2
\nn
&=\oneover{L}E_Q\,\Tr B^{-1}\left( {V_X'}^{2}-{V_Q'}^2 \right)
\nn
&\le\oneover{L}E_Q\,\Tr B^{-1} {V_X'}^{2}.
\label{eq:32}
\end{align}
We can evaluate the trace further as
\begin{align}
&\Tr B^{-1} {V_X'}^{2}
=\Tr {V_X'}^{\oneover{2}} B^{-1} {V_X'}^{\oneover{2}} {V_X'}
\nn
&\le \norm{{V_X'}^{\oneover{2}} B^{-1} {V_X'}^{\oneover{2}}} \cdot \Tr {V_X'}
\le \norm{{V_X'}^{\oneover{2}} B^{-1} {V_X'}^{\oneover{2}}},
\label{eq:33}
\end{align}
where we used $\Tr {V_X'}\le\Tr {V_X}=1$ from \eqref{eq:18}.
From \eqref{eq:27} we have
$\norm{B^{-\oneover{2}} {V_X'} B^{-\oneover{2}}}\le 1$.
Thus from the $C^*$ identity, we obtain
\begin{align}
&\norm{{V_X'}^{\oneover{2}} B^{-1} {V_X'}^{\oneover{2}}}
=\norm{B^{-\oneover{2}}{V_X'}^{\oneover{2}} }^2
\nn
&=\norm{{V_X'}^{\oneover{2}}B^{-\oneover{2}}}^2
=\norm{B^{-\oneover{2}} {V_X'} B^{-\oneover{2}}}
\le 1.
\label{eq:34}
\end{align}
Combining inequalities from \eqref{eq:31} to \eqref{eq:34},
we obtain
\begin{align}
E\left\Vert \oneover{L}\sum_{l=1}^{L}V'_{X_l}-V'_{Q} \right\Vert_1
\le \left(\frac{\Tr B}{L}\right)^{\oneover{2}}.
\label{eq:35}
\end{align}
Now combining \eqref{eq:29} \eqref{eq:30} \eqref{eq:35}
gives the assertion.
\end{proof}

\begin{proof}[Proof of Theorem~\ref{thm:resolvability}]
It is enough to show that for any $R>I(P;V)$, $R$ is achievable, i.e.,
there exists a sequence of codes $\Phi_n\subset\X^n$
with size $L_n=e^{nR}$ such that
$\lim_{n\to\infty} d(V_{\Phi_n},V_{P^n}) =0$.
The random coding method is applied for this purpose.
Let $X^n_{1},X^n_{2},\dots,X^n_{L_n}$ be random variables
independently and identically subject to $P^n(x^n)$
and apply Theorem~\ref{thm:non-asymp} to this case.
We can take a real number $a$ satisfying $R>a>I(P;V)$
and let $B=e^{na}V_{P^n}$. Then we have from \eqref{eq:26} that
\begin{multline}
E\left\Vert \oneover{L_n}\sum_{l=1}^{L_n}V_{X^n_l}-V_{P_n} \right\Vert_1
\\
\le 4\sqrt{2}\sqrt{E\Tr(V_{X^n}-e^{na}V_{P_n})_+}
+\left(\frac{e^{na}}{L_n}\right)^{\oneover{2}}.
\label{eq:36}
\end{multline}
The first term goes to zero from the definition
of the sup-mutual information rate \eqref{eq:14},
and the second term obviously goes to zero,
which completes the proof.
\end{proof}


\section{Divergence Spectrum Rate}

The inf- and sup-mutual information spectrum rate
defined in \eqref{eq:13} \eqref{eq:14}
are closely related to the inf- and sup-divergence spectrum rate
\cite{Han:Springer2003,Nagaoka1998,NH:2007} defined below.
We review the definition and several useful representations of
these information spectrum quantity.
Let $\vec\rho=\{\rho_n\}_{n=1}^{\infty}$
and $\vec\sigma=\{\sigma_n\}_{n=1}^{\infty}$
be general sequences of states,
where each $\rho_n$ and $\sigma_n$ are density operators
on a Hilbert space $\H^n$.
The inf- and sup-divergence spectrum rate are defined as follows.
\begin{defn}[Nagaoka \cite{Nagaoka1998}]
\begin{align*}
\Du(\vec\rho||\vec\sigma)
\Def
\sup\Set{a | \lim_{n\to\infty}\Tr\rho_n\Set{\rho_n-e^{na}\sigma_n>0}=1 }
\\
\Do(\vec\rho||\vec\sigma)
\Def
\inf\Set{a | \lim_{n\to\infty}\Tr\rho_n\Set{\rho_n-e^{na}\sigma_n>0}=0 }
\end{align*}
\end{defn}
In the \iid case when
$\rho_n=\rho^{\otimes n}$ and $\sigma_n=\sigma^{\otimes n}$,
we have \cite{NH:2007,HP:1991,ON:2000}
$\Du(\vec\rho||\vec\sigma)=\Do(\vec\rho||\vec\sigma)=D(\vec\rho||\vec\sigma)$.
In this manuscript we focus on $\Do(\vec\rho||\vec\sigma)$
in the general setting.
Another form of the information spectrum quantity
are defined in \cite{BD:ISIT2006}:
\begin{align*}
\Do_2(\vec\rho||\vec\sigma)
:=\inf\Set{a | \lim_{n\to\infty}\Tr(\rho_n-e^{na}\sigma_n)_+=0 },
\end{align*}
and in \cite{DR:IT2009,Datta:IT2009,Keiji:2010}:
\begin{align}
\Do_3(\vec\rho||\vec\sigma)
&:=\inf\Bigl\{ a \Bigm\vert \exists\vec{\rho'}=\{\rho'_n\}_{n=1}^{\infty},
\nn
&0\le\rho'_n\le e^{na}\sigma_n,\;
\lim_{n\to\infty}\tnorm{\rho_n-\rho'_n}=0 \Bigr\}
\label{eq:37}
\end{align}
These quantities are known to be equal.
\begin{lem}[\cite{BD:ISIT2006,DR:IT2009,Datta:IT2009}]
\begin{align}
\Do(\vec\rho||\vec\sigma)
=\Do_2(\vec\rho||\vec\sigma)
=\Do_3(\vec\rho||\vec\sigma)
\label{eq:38}
\end{align}
\end{lem}

Given a general sequence of c-q channel
$\vec{V}=\{V^n\}_{n=1}^{\infty}$
and that of probability functions $\vec{P}=\{P^n\}_{n=1}^{\infty}$,
let
\begin{align*}
\rho_n:=\bigoplus_{x^n\in\X^n}P^n(x^n)V_{x^n},
\quad
\sigma_n:=\bigoplus_{x^n\in\X^n}P^n(x^n)V_{P^n}.
\end{align*}
Then the inf- and sup-mutual information spectrum rate
\eqref{eq:13} \eqref{eq:14} are, respectively, regarded as
the inf- and sup-divergence spectrum rate between
$\vec{\rho}=\{\rho_n\}_{n=1}^{\infty}$
and $\vec{\sigma}=\{\sigma_n\}_{n=1}^{\infty}$.
Especially it should be noted that
\begin{align}
\Io(\vec P,\vec V)
&=\inf\Bigl\{ a \Bigm\vert \exists\{{V'}^n\}_{n=1}^{\infty},
\,\forall x^n,\,0\le V'_{x^n}\le e^{na}V_{P^n},
\nn
&\lim_{n\to\infty}\sum_{x^n}P^n(x^n)\,\tnorm{V_{x^n}-V'_{x^n}}=0 \Bigr\}
\label{eq:39}
\end{align}
from the representation \eqref{eq:37},
which shows the existence of $V'_{x^n}$
approximating $V_{x^n}$ and uniformly bounded by $e^{na}V_{P^n}$
for any $a>\Io(\vec P,\vec V)$.
Such an observation is essential in the proof of Theorem~\ref{thm:non-asymp}
and later discussions.


\section{c-q Wiretap Channel Coding}

We review the c-q wiretap channel coding theorem
\cite{Devetak:IT2005,Hayashi:Springer2006}.
In c-q wiretap channel coding,
a sender Alice will send
a private message to a legitimate receiver Bob
by multiple usage of a c-q channel
\begin{textmath}
W : x\in\X\rightarrow W_x\in\S(\H_B),
\end{textmath}
where $\H_B$ is a Hilbert space possessed by Bob.
At the same time, an eavesdropper Eve
will wiretap the communication from Alice to Bob,
which is represented by a c-q channel
\begin{textmath}
V : x\in\X\rightarrow V_x\in\S(\H_E).
\end{textmath}

Alice will send a private message $k\in\{1,2,\dots,M_n\}$ to Bob using
the \iid extension of the channel $W$,
\begin{multline}
W^n : x^n=(x_1,x_2,\dots,x_n)\in\X^n
\\
\mapsto
W_{x^n}:=W_{x_1}\otimes W_{x_2}\otimes\dots\otimes W_{x_n}
\in\S(\H_B^{\otimes n}).
\label{eq:40}
\end{multline}
For sending the private massage $k$
and introducing confusion to Eve simultaneously,
Alice will choose an input sequence $x^n$ randomly
subject to a probability function $Q_{n,k}(x^n)$.
In other words,
encoding by Alice is described by a stochastic encoder,
\begin{align}
Q_n: k\in\{1,2,\dots,M_n\}\mapsto Q_{n,k}(\cdot)\in\P(\X^n),
\label{eq:41}
\end{align}
where $\P(\X^n)$ is the set of probability functions on $\X^n$.
First we consider the case when eavesdropping by Eve is done
by the \iid extension of $V$ defined in \eqref{eq:2}
for readers' convenience.
Then Bob and Eve will obtain, respectively, the following quantum states,
\begin{align}
Q_{n,k}W^n&:=\sum_{x^n\in\X^n}Q_{n,k}(x^n)W_{x^n},
\label{eq:42}
\\
Q_{n,k}V^n&:=\sum_{x^n\in\X^n}Q_{n,k}(x^n)V_{x^n}.
\label{eq:43}
\end{align}
Bob will recover the message $k$ by using a $M_n$-valued POVM
$Y_n=\{Y_{n,k}\}_{k=1}^{M_n}$ on $\S(\H_B^{\otimes n})$,
which is called a decoder.
A pair of an encoder and a decoder
$\Phi_n=(Q_n,Y_n)$ is called a code with the size $|\Phi_n|:=M_n$.
If the message $k$ is subject to the uniform distribution,
the error probability of a code $\Phi_n$ is given by
\begin{align}
\Pe(\Phi_n):=\oneover{M_n}\sum_{k=1}
\left\{ 1-\Tr (Q_{n,k}W^n)Y_{n,k} \right\}.
\label{eq:44}
\end{align}

The aim of c-q wiretap channel coding is
to make the error probability $\Pe(\Phi_n)$ for Bob to be $0$ asymptotically
and to make the encoding rate $\frac{\log M_n}{n}$ as large as possible.
At the same time,
Alice and Bob will choose a code $\Phi_n$ so that
Eve should not obtain any information of the message,
which is measured by the trace distance in the average sense,
\begin{align*}
d(\Phi_n):=\oneover{M_n(M_n-1)}\sum_{k\neq l}
\left\Vert Q_{n,k}V^n-Q_{n,l}V^n \right\Vert_1.
\end{align*}
Another measure is given by the mutual information,
\begin{align*}
I(\Phi_n):=\sum_{k=1}^{M_n}\oneover{M_n}D(Q_{n,k}V^n||\overline Q_{n}V^n),
\end{align*}
where $\overline Q_{n}V^n:=\oneover{M_n}\sum_{k=1}^{M_n}Q_{n,k}V^n$.
Here we only consider $d(\Phi_n)$ for simplicity.
The secrecy capacity, or the c-q private capacity, $C_S$ is defined by
the supremum of the rate satisfying the required properties.
\begin{defn}[achievable rate]
\begin{multline}
\text{$R$ is achievable}
\DEF
\exists\{\Phi_n\}_{n=1}^{\infty},
\;
\liminf_{n\to\infty}\frac{\log |\Phi_n|}{n}\ge R
\\
\;\AND
\lim_{n\to\infty}\Pe(\Phi_n)=0
\;\AND
\lim_{n\to\infty}d(\Phi_n)=0.
\label{eq:45}
\end{multline}
\end{defn}
\begin{defn}[secrecy capacity, c-q private capacity]\label{def:cs}
\begin{align*}
C_S(W,V):=
\sup\Set{R |\text{$R$ is achievable}}.
\end{align*}
\end{defn}
The following theorem was shown in
\cite{Devetak:IT2005,Hayashi:Springer2006}.
\begin{thm}[Devetak \cite{Devetak:IT2005}, Hayashi \cite{Hayashi:Springer2006}]
\begin{multline*}
C_S=\lim_{n\to\infty}\oneover{n}
\sup_{P_n,T_n}\big\{I(P_n;T_nW^n)-I(P_n;T_nV^n)\big\},
\end{multline*}
where $T_n$ is taken over the set of conditional probabilities,
i.e.~Markov kernels, from a set $\T^n$ to $\X^n$,
and $P_n$ is taken over the set of probability functions on $\T_n$.
\end{thm}

We consider an information spectrum setting,
where general sequences of legitimate channels $\vec W=\{W^n\}_{n=1}^{\infty}$
and wiretap channels $\vec V=\{V^n\}_{n=1}^{\infty}$
are, respectively, given by
$W^n:x^n\in\X^n\mapsto W_{x^n}\in\S(\H_A^n)$,
and
$V^n:x^n\in\X^n\mapsto V_{x^n}\in\S(\H_E^n)$.
The encoding and decoding system
for sending the private message from Alice to Bob is defined
in the same way as the \iid case.
We can also define the secrecy capacity
$C_S(\vec W,\vec V)$ as Definition~\ref{def:cs}.
Then we have the following theorem.
\begin{thm}
\begin{align}
C_S(\vec W,\vec V)
&=\sup_{\vec P,\vec T}\big\{ \Iu(\vec P; \vec T \vec W)
-\Io(\vec P;\vec T \vec V) \big\}
\label{eq:46}
\\
&=\sup_{\vec P,\vec T:\,\Io(\vec P;\vec T \vec V)=0}
\Iu(\vec P; \vec T \vec W),
\label{eq:47}
\end{align}
where $\vec T=\{T_n\}_{n=1}^{\infty}$ is a sequence of Markov maps,
$\vec T \vec V=\{T_nV^n\}_{n=1}^{\infty}$, and
$\vec P=\{P_n\}_{n=1}^{\infty}$ is a sequence of probability functions.
The supremum is taken over such possible choice of sequences.
\end{thm}

First, We show the outline of the direct part:
\begin{align}
C_S(\vec W,\vec V)
\ge\sup_{\vec P,\vec T}
\big\{ \Iu(\vec P; \vec T \vec W)-\Io(\vec P;\vec T \vec V) \big\}
\label{eq:48}
\end{align}
by using the random coding argument.
Let $X_{k,l}^n$ $(k=1,\dots,M_n,\,l=1,\dots,L_n)$
be random variables independently and identically subject to $P^n(x^n)$.
For sending a private message $k\in\{1,2,\dots,M_n\}$,
Alice will input one of $X_{k,l}^n$ $(l=1,\dots,L_n)$
subject to the uniform distribution, i.e., Alice will use
the stochastic encoder,
\begin{align*}
Q_n:k\in\{1,\dots,M_n\}\mapsto
Q(x^n|k)=\oneover{L_n}\sum_{l=1}^{L_n}\delta_{X_{k,l}^n}(x^n).
\end{align*}
As a decoder, Bob will utilize the POVM $\{Y_{n,k,l}\}$
for message transmission of $(k,l)$ developed in
the information spectrum approach \cite{HN:2002} for c-q channel coding,
and the decoder for c-q wiretap channel coding
is represented by $Y_{n,k}=\sum_{l}Y_{n,k,l}$.
We chose $M_n$ and $L_n$ so that
$M_n=e^{nR_1}$, $R_1=\Iu(\vec P;\vec W)-\Io(\vec P;\vec V)-2\epsilon$,
$L_n=e^{nR_2}$, $R_2=\Io(\vec P;\vec V)+\epsilon$,
and hence, we have $M_nL_n=e^{n(\Iu(\vec P;\vec W)-\epsilon)}$.
Then from \cite{HN:2002}, Bob can decode the message
$(k,l)$ reliably. More precisely, we have
$\lim_{n\to\infty}E[ P_e (\Phi_n) ]$.
On the other hand, from the triangle inequality and
the resolvability coding (Theorem~\ref{thm:non-asymp}), we have
\begin{align}
E[d (\Phi_n)]
&=E\left\Vert Q_{n,k}V^n-Q_{n,l}V^n \right\Vert_1
\nn
&\le 2 E\left\Vert \oneover{L_n}\sum_{l=1}^{L_n}V_{X^n_{k,l}}
-V_{Q_n} \right\Vert_1
\xrightarrow{n\to\infty}  0
\label{eq:49}
\end{align}
Using the argument by Markov inequality we can show
existence of a code $\Phi_n$ satisfying
$\lim_{n\to\infty} P_e (\Phi_n)=0$ and $\lim_{n\to\infty} d (\Phi_n)=0$,
which means that
any rate satisfying
$R<\Iu(\vec P;\vec W)-\Io(\vec P;\vec V)$ is achievable.
Replacing $\vec W$ and $\vec V$ with  $\vec T \vec W$ and $\vec T \vec V$,
we obtain \eqref{eq:48}.

Second, we show the outline of the converse part.
Since we have
\begin{align}
&\sup_{\vec P,\vec T:\,\Io(\vec P;\vec T \vec V)=0}
\Iu(\vec P; \vec T \vec W)
\nn
&=\sup_{\vec P,\vec T:\,\Io(\vec P;\vec T \vec V)=0}
\big\{ \Iu(\vec P; \vec T \vec W)-\Io(\vec P;\vec T \vec V) \big\}
\nn
&\le\sup_{\vec P,\vec T}
\big\{ \Iu(\vec P; \vec T \vec W)-\Io(\vec P;\vec T \vec V) \big\},
\label{eq:50}
\end{align}
it is enough to show that
\begin{align}
C_S(\vec W,\vec V)
\le\sup_{\vec P,\vec T:\,\Io(\vec P;\vec T \vec V)=0}
\Iu(\vec P; \vec T \vec W).
\label{eq:51}
\end{align}
For any achievable rate $R$, there exists
a sequence of codes $\Phi_n=(Q_n,Y_n)$ satisfying \eqref{eq:45}.
We apply the converse argument of the message transmission in \cite{HN:2002}
to the sequence of channels $\vec Q \vec W$ and obtain
\begin{align}
R\le\Iu(\vec P_{\text{mix}}; \vec Q \vec W),
\label{eq:52}
\end{align}
where $\vec P_{\text{mix}}=\{P_{n,\text{mix}}\}_{n=1}^{\infty}$
is the uniform distribution on $\{1,2,\dots,M_n\}$.
Let $V'_{n,k}:=\sum_{l}P_{n,\text{mix}}(l) Q_{n,l}V^n$ $(k=1,2,\dots,M_n)$,
although they are the same.
Using the triangle inequality we have
\begin{align*}
&\sum_{k}P_{n,\text{mix}}(k)
\left\Vert Q_{n,k}V^n- V'_{n,k} \right\Vert_1
\nn
&=\oneover{M_n}\sum_{k=1}
\left\Vert \oneover{M_n}\sum_{l=1} \left\{
Q_{n,k}V^n-  Q_{n,l}V^n
\right\} \right\Vert_1
\nn
&\le\oneover{M_n(M_n-1)}\sum_{k\neq l}
\left\Vert Q_{n,k}V^n-Q_{n,l}V^n \right\Vert_1
\xrightarrow{n\rightarrow\infty} 0.
\end{align*}
At the same time, it obviously holds that
\begin{align}
V'_{n,k}\le e^{n\cdot 0} \sum_{l}P_{n,\text{mix}}(l) Q_{n,l}V^n.
\label{eq:53}
\end{align}
This means $V'_{n,k}$ is an approximation of $Q_{n,k}V^n$
and bounded uniformly as \eqref{eq:53}.
Thus from \eqref{eq:39} we have $\Io(\vec P_{\text{mix}}; \vec Q \vec V)=0$.
Combining this and \eqref{eq:52} we obtain \eqref{eq:51}.


\section{q-q Channel Capacity}

In this section,
q-q channel coding \cite{Shor:2002,Devetak:IT2005}
is studied in the information spectrum setting.
We consider a sequence of quantum channels $\vec\E=\{\E_n\}_{n=1}^{\infty}$,
where each $\E_n$ is a TP-CP map $\E_n:\S(\H_A^n)\rightarrow\S(\H_B^n)$.
Introducing error correction,
we want to send quantum states on a Hilbert space $\H_n$
faithfully over the channel.
An encoder and a decoder are described by TP-CP maps,
\begin{align*}
\C_n: \S(\H_n)\rightarrow\S(\H_A^n),
\quad
\D_n: \S(\H_B^n)\rightarrow\S(\H_n).
\end{align*}
The performance of the code $\Phi_n=(\C_n,\D_n)$
is measured by the fidelity, or equivalently, the trace distance,
\begin{align*}
P_e(\Phi_n):=\max_{\ket{\phi}\in\H_n}
\tnorm{\pure{\phi}-\D_n\circ\E_n\circ\C_n(\pure{\phi})}.
\end{align*}
The q-q capacity $C_Q(\vec\E)$ is defined as
the supremum of the rate $\frac{\log \dim\H_n}{n}$ satisfying
$\lim_{n\to\infty}\Pe(\Phi_n)=0$.
\begin{defn}[achievable rate]
\begin{multline*}
\text{$R$ is achievable}
\DEF
\exists\{\Phi_n\}_{n=1}^{\infty},
\\
\;
\liminf_{n\to\infty}\frac{\log \dim\H_n}{n}\ge R
\;\AND
\lim_{n\to\infty}\Pe(\Phi_n)=0
\end{multline*}
\end{defn}
\begin{defn}[q-q capacity]\label{def:qq}
\begin{align*}
C_Q(\vec\E):=\sup\Set{R |\text{$R$ is achievable}}.
\end{align*}
\end{defn}

Let $\vec\F=\{\F_n\}_{n=1}^{\infty}$,
$\F_n:\S(\H_A^n)\rightarrow\S(\H_E^n)$ be a sequence of
complementary channels of $\vec\E_n$.
Given a set of orthogonal vectors
$\O_n=\{\ket{x^n}\}_{x^n\in\X^n}$,
namely ONS which is not always complete,
we can define c-q channels corresponding to $\E_n$ and $\F_n$ as follows,
\begin{align*}
W(\O_n,\E_n)&:x^n\in\X^n\mapsto \pure{x^n}\mapsto \E_n(\pure{x^n}),
\\
W(\O_n,\F_n)&:x^n\in\X^n\mapsto \pure{x^n}\mapsto \F_n(\pure{x^n}).
\end{align*}
Sequences of these c-q channels are
written as $W(\vec\O,\vec\E)$ and $W(\vec\O,\vec\F)$.
Using the argument to relate the c-q private capacity
to the q-q capacity developed by Devetak \cite{Devetak:IT2005},
we have the following theorem
through discussions similar to the previous section.
\begin{thm}
\begin{align*}
&C_Q(\vec\E)
=\sup\Bigl\{
\Iu(\vec P,W(\vec\O,\vec\E\circ\vec\G))
-\Io(\vec P,W(\vec\O,\vec\F\circ\vec\G))
\Bigm|
\\
&\quad
\vec P=\{P_n\}_{n=1}^{\infty},
\vec\G=\{\G_n\}_{n=1}^{\infty},
\vec\O=\{\O_n\}_{n=1}^{\infty}
\Bigr\}
\\
&=\sup\Bigl\{
\Iu(\vec P,W(\vec\O,\vec\E\circ\vec\G))
\Bigm|
\vec P=\{P_n\}_{n=1}^{\infty},
\\
&\quad
\vec\G=\{\G_n\}_{n=1}^{\infty},
\vec\O=\{\O_n\}_{n=1}^{\infty},
\Io(\vec P,W(\vec\O,\vec\F\circ\vec\G))=0
\Bigr\},
\end{align*}
where $\G_n$ is taken from TP-CP maps,
$\vec\E\circ\vec\G$ denotes $\{\E_n\circ\F_n\}_{n=1}^{\infty}$,
$\O_n$ is taken from ONS on the input system of $\G_n$,
and $P_n$ is taken from probability functions on $\O_n$.
\end{thm}




\section*{Acknowledgement}

This research was partially supported by MEXT Grant-in-Aid
(A) No.~20686026 ``Project on Multi-user Quantum Network''
and (B) No.~21740066.


\end{document}